\documentclass[aps,pre,onecolumn,a4paper,footinbib,longbibliography,groupedaddress,floatfix,superscriptaddress]{revtex4-2}

\usepackage[dvipsnames]{xcolor}
\definecolor{linkcolor}{rgb}{0.3,0.3,1.0}
\usepackage[pdftex,colorlinks=true,linkcolor=linkcolor,citecolor=linkcolor,urlcolor=linkcolor,hyperindex=true,hyperfigures=true]{hyperref}
\usepackage{natbib}
\usepackage{amssymb,amsmath,amsfonts}
\usepackage{graphicx}
\usepackage{float}

\begin{document}

\title{Physical properties of a perfect pasta sauce}

\author{Daniel Maria Busiello}
\affiliation{Max Planck Institute for the Physics of Complex Systems, Dresden, Germany}
\affiliation{Department of Physics and Astronomy ``Galileo Galilei'', University of Padova, Padova, Italy}
\author{Vincenzo Maria Schimmenti}
\affiliation{Max Planck Institute for the Physics of Complex Systems, Dresden, Germany}
\author{Ivan Di Terlizzi}
\affiliation{Max Planck Institute for the Physics of Complex Systems, Dresden, Germany}
\affiliation{Ludwig-Maximilians-Universit\"at M\"unchen, Arnold-Sommerfeld-Center for Theoretical Physics, M\"unchen, Germany}

\begin{abstract}
Physical phenomena are all around us, and this is especially true in the kitchen. Heat is a principal actor in cooking, driving the transformation of ingredients and their molecular components into, hopefully, delicious dishes. Here we expand our article published in Physics Today \textbf{79}(5), 52--54 (2026)~\cite{busiello2026physical}, looking at pasta sauces as soft-matter dispersions, where fat, water, proteins and starch coexist without separating. Using simple physical concepts, from Laplace pressure to shear thinning, we explain how emulsifiers and stirring keep a sauce together, how gelatinized starch slows down droplet merging, and how temperature affects these mechanisms. We then apply these ideas to Cacio e Pepe, Carbonara, tomato sauce and Pesto, and discuss how to identify and fix a sauce that separates. Physics will not replace a good cook, but it can explain why their tricks work.
\end{abstract}

\maketitle

In an Italian kitchen, the protagonists are often pasta and a sauce. To create a sauce that is smooth and clings well to the pasta, a cook must rely on a combination of factors, including texture, viscosity, and the wetting properties that govern how the sauce spreads and adheres to the pasta surface.

At heart, sauces are soft-matter dispersions: many components coexist in a metastable state in which fat, water, proteins, and carbohydrates share space without separating. In the sauce for spaghetti Aglio e Olio, a dish made with generous amounts of garlic and olive oil, starch-enriched pasta water helps stabilize the oil--water dispersion by weakly adsorbing onto oil droplets and thickening the surrounding liquid, preventing large oil globules from forming. Tomato-based sauces benefit in a similar way: without the viscosity-enhancing effects of both starch from the pasta and pectin from the tomatoes, the sauces would stay too fluid to remain on the pasta and would hence drain away.

Starches and other thickeners are used in the same way in many other cuisines, for instance in Chinese cornstarch-based sauces, Indian gravies, and Mexican moles. The physics behind these preparations explains why traditional techniques work and how to obtain, in a reproducible way, a smooth sauce that clings to the pasta.

\section*{How sauces stay together}

Whether a dispersion separates or becomes stable and uniform is set by the physics of the interfaces between the sauce's components, such as fat droplets and the surrounding water. The pressure difference $\Delta p$ between the interior and exterior of a curved droplet interface is proportional to the surface tension $\sigma$, which reflects the tendency of the interface to minimize its area, and is inversely proportional to the droplet radius $R$ (Laplace's law)~\cite{gennes2004capillarity}: $\Delta p \simeq 2\sigma/R $. A dispersion of small droplets makes the sauce homogeneous, but it is also thermodynamically unfavourable. Indeed, at fixed oil volume the total interfacial area scales as $1/R$, and the system lowers its free energy by coarsening~\cite{gupta2016nanoemulsions}. Droplets merge upon contact (coalescence), while the higher $\Delta p$ of small droplets drives the diffusive transfer of oil toward larger ones (Ostwald ripening)~\cite{lifshitz1961kinetics,taylor1998ostwald,kabalnov2001ostwald}. Keeping droplets small therefore requires a continuous energy input.

Two strategies can counter the component separation effect and stabilize the dispersion. The first is to introduce ingredients such as emulsifiers, which hinder droplet merging and adsorb at oil--water interfaces to lower the surface tension $\sigma$~\cite{dickinson2009hydrocolloids,zhu2019review}. The second is to vigorously mix the sauce to maintain a small droplet radius $R$. Small droplets are also less prone to separate by gravity: by Stokes' law, their terminal rising or settling velocity scales as $v \propto \Delta\rho\, g R^{2}/\eta$, where $\Delta\rho$ is the density difference between droplet and liquid, $g$ the gravitational acceleration, and $\eta$ the viscosity of the surrounding liquid. Starch, such as that released into water by boiled pasta, helps stabilize the dispersion through a complementary mechanism. Once heated above their gelatinization temperature~\cite{vandersman2011prediction,carlstedt2015understanding}, starch granules swell and release amylose chains, which form a loose network~\cite{teyssandier2011solgel} that slows the drainage of thin liquid films between droplets and reduces their likelihood of merging. The same process takes place in the pasta itself, which softens as its starch absorbs water and gelatinizes during boiling.

Rheology is another factor that helps explain the texture and viscosity of sauces~\cite{FISCHER2009740}. When a sauce is stirred or poured, the key quantity is the effective viscosity $\eta$, which measures the resistance of a fluid to flow under shear. In many sauces, it is beneficial for the viscosity to decrease as the shear rate $\dot{\gamma}$ (a measure of how quickly the sauce is being mixed) increases, i.e., $d\eta/d\dot{\gamma} < 0$ (shear thinning). That behavior allows the sauce to spread easily during mixing, when $\dot{\gamma}$ is high, yet cling to the pasta at rest, when $\dot{\gamma}$ is low. Some sauces also exhibit a small yield stress $\tau_y$, the minimum stress required to initiate flow, which helps resist drainage from the pasta surface~\cite{bonn2017yield}. In the kitchen, $\eta$ and $\tau_y$ are mostly controlled through starch and pectin~\cite{renzetti2025hydrogen}.

Many of the interfacial and rheological effects are strongly influenced by temperature. Heat drives nearly every transformation in a sauce: it reduces viscosity ($\eta(T)$ decreases with temperature $T$), promotes mixing, swells and gelatinizes starch, melts fats, and unfolds proteins. Yet it also increases the risk of destabilization through aggregation, a process in which unfolded proteins come together to form clumps.

A cook should therefore use different temperatures at different stages of the preparation. Higher temperatures are essential at the onset of sauce preparation, as they allow fats to melt and starches to gelatinize, enabling the thickening and mixing of components that stabilize the sauce. Finishing the sauce off the heat allows it to reach its final texture and coat the pasta evenly. A classic example is the technique of \emph{mantecatura}, used in pasta dishes and risotto, in which the dish is rapidly stirred off heat while fats from cheese and butter are incorporated to create a creamy consistency. At that stage, emulsifiers and stabilizing particles coat dispersed droplets without triggering protein aggregation, while tossing and stirring help both reduce droplet size and incorporate air.

\section*{Into the kitchen}

Protein-rich sauces are sensitive to heat, which promotes protein unfolding and aggregation. A prime example is Cacio e Pepe, a classic Italian dish made with pecorino cheese and black pepper, in which the smooth cheese-based sauce evenly coats the pasta. Despite the short list of ingredients, preparing this dish requires extra care, since cheese and water mixtures are notoriously prone to separation when heated, as seen for example in Swiss cheese fondue~\cite{bertschRheologySwissCheese2019}. Pecorino cheese contains mostly casein, together with small amounts of whey proteins, which at low to moderate temperatures can adsorb at the interfaces between fat and water droplets and thereby stabilize dispersions.

\begin{figure*}
    \centering
    \includegraphics[width=0.7\textwidth]{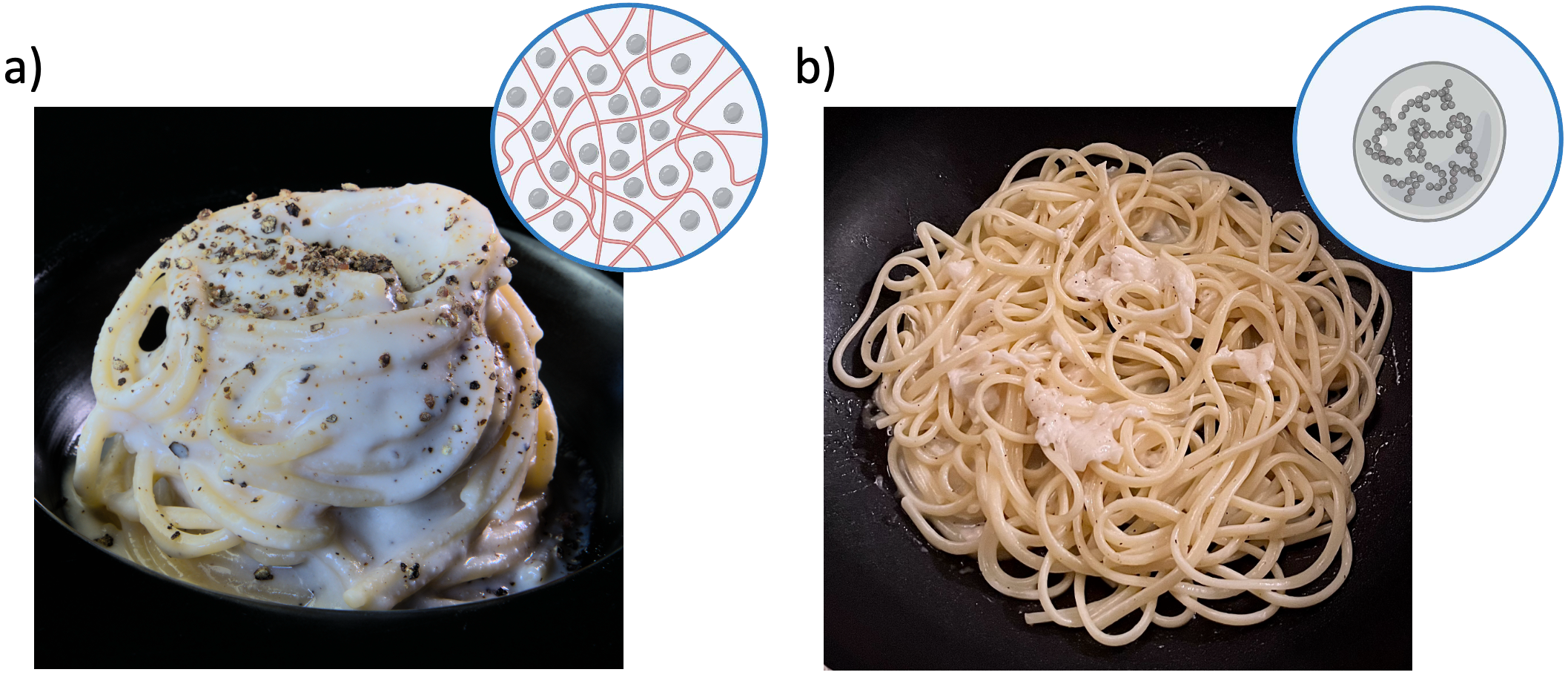}
    \caption{Visualizing stabilization in Cacio e Pepe, a traditional Italian sauce made with pecorino cheese and black pepper. (a) A velvety sauce has gelatinized starch, which forms a viscoelastic network that traps dispersed fat and protein (as depicted in the inset) and maintains a smooth, cohesive texture. (b) A separated sauce has clumping caused by protein aggregation (visualized in the inset) at high temperature. (Panel (a) photo by Simone Frau; insets created using BioRender.)}
    \label{fig:figure1}
\end{figure*}

If present in sufficient amounts, gelatinized starch increases effective viscosity and helps confine fat- and protein-rich droplets, which suppresses collisions and phase separation~\cite{bartolucci2025phase}. As a result, the sauce remains smooth and cohesive as it coats the pasta, even at elevated temperatures. Figure~\ref{fig:figure1}(a) shows a Cacio e Pepe with a velvety sauce clinging to the pasta. Casein is relatively heat stable, but temperatures above about $65\,^\circ\mathrm{C}$ can promote protein aggregation and the loss of emulsifying action in cheese-rich mixtures. If the sauce encounters nearly $100\,^\circ\mathrm{C}$ pasta without enough starch to provide stabilization, the result can be visible clumping and a stringy sauce, like the one shown in Fig.~\ref{fig:figure1}(b).

Another famous pasta dish, Carbonara, is traditionally prepared with egg yolks, pecorino, and guanciale (cured pork jowl). The stability of the sauce relies on molecular emulsifiers, primarily lecithin and yolk proteins, that lower interfacial tension and coat dispersed fat droplets~\cite{anton2013egg}. (The same mechanism is responsible for stabilizing mayonnaise~\cite{kiosseoglou1983influence}.) The mechanism is rapid and efficient, but sensitive to heat. Above $65$--$70\,^\circ\mathrm{C}$, yolk proteins denature and coagulate, and the emulsion can fail. When this happens, the sauce becomes grainy or greasy, but it does not form the large clumps seen in Cacio e Pepe.

Analogous principles apply to vegetable-based sauces. Tomato sauces, for example, are dispersions of pulp particles in a liquid phase rich in pectin, sugars, and other dissolved solids, all of which increase viscosity~\cite{bayod2008rheological}. Evaporation during the cooking process and the addition of starchy pasta water can enhance coating by further increasing $\eta$. Pesto, on the other hand, behaves as a particle-stabilized dispersion, where nut fragments, herbs, and grated cheese accumulate at oil--water interfaces during mixing and form a weak network that slows the growth of large oil drops~\cite{binks2002particles}.

\section*{Perfecting, not by accident}

Even when all these principles are taken into account, a sauce can still fail, and its appearance indicates what went wrong and how to fix it. A loss of gloss and the appearance of visible oil beads indicate inadequate interfacial coverage: there is not enough emulsifier at the interfaces, $\sigma$ remains high, and oil droplets coalesce. A cook can remedy that problem by applying moderate shear through mixing the sauce with a spoon and adding small amounts of an emulsifier, such as a knob of butter, or a gelatinized starch. Grainy clumps are a signature of protein aggregation caused by excessive heat. To fix that, a cook should return the sauce to a lower temperature window, gently dilute it with starchy water to separate the aggregates, and mix it again to reset the droplet size $R$ and restore a smooth dispersion. When those adjustments fail, a blender can provide the needed shear.

From Aglio e Olio to Pesto, from Cacio e Pepe to Carbonara, the same physics applies: control droplet size, viscosity, and temperature, and the sauce will come out right (almost) every time.

\begin{acknowledgements}
\noindent The authors thank all contributors to the Cacio\&Paper project for their help and support. Figure~\ref{fig:figure1} insets were created using BioRender.com.
\end{acknowledgements}

\bibliography{Bibliography}

\end{document}